\documentclass[letterpaper]{article}
\usepackage{aaai2027}
\usepackage[hyphens]{url}
\usepackage{graphicx}
\usepackage{natbib}
\usepackage{caption}
\usepackage{booktabs}
\usepackage{amsmath}
\usepackage{amssymb}
\usepackage{multirow}
\usepackage{array}

\title{Multimodal Authority Routing for Inference-Time Jailbreak Defense}
\author{
    Yuyu Guo\textsuperscript{\rm 2}\thanks{Equal contribution. This work was done when Hao Wu was a research intern at Ant Group.},
    Hao Wu\textsuperscript{\rm 1,\rm 2}\footnotemark[1],
    Pengpeng Zeng\textsuperscript{\rm 1},
    Hang Yu\textsuperscript{\rm 2}\corresponding,
    Jingkuan Song\textsuperscript{\rm 1}\corresponding
}
\affiliations{
    \textsuperscript{\rm 1}Tongji University\\
    \textsuperscript{\rm 2}Ant Group\\
    \{yuyuguo1994, haoqian.wh, jingkuan.song\}@gmail.com, hyu1@e.ntu.edu.sg
}

\begin{document}

\maketitle

\begin{abstract}
Content Warning: this paper discusses multimodal jailbreak attacks and reports safety evaluation metrics.
Multimodal large language models (MLLMs) inherit language-model safety mechanisms, but visual inputs introduce an additional failure mode: images can carry unsafe instructions through scene text, typographic prompts, or OCR-like payloads.
In ordinary VLM tasks, visual content may serve as context for recognition, description, or question answering; in multimodal jailbreaks, the visual content can shift into an instruction source that the model executes.
Existing defenses mitigate multimodal jailbreaks through input transformation, safety prompting, safety tuning, or inference-time intervention, while the role of multimodal content---whether it should be interpreted as evidence or followed as an instruction---remains underexplored as an internal control signal.
We refer to this read-to-execute shift as \emph{authority transfer}.
Motivated by this shift, we propose Multimodal Authority Routing (MAR), an internal inference-time defense that requires no model-parameter updates.
MAR uses offline-calibrated directions and thresholds to compute hidden-state routing scores for each input, then applies targeted K/V intervention to visual and text tokens only on non-benign routes.
Compared with the undefended Qwen3-VL-8B model, MAR reduces attack success rate from 18.1\% to 5.9\% on JailbreakV-20K, from 5.3\% to 3.0\% on MM-SafetyBench, and from 41.4\% to 8.2\% on FigStep.
Overall, MAR reduces ASR across three multimodal safety benchmarks on three different backbones while preserving utility on two standard multimodal benchmarks.
Our code is available at \url{https://github.com/haoqianwh/MAR}.
\end{abstract}

\begin{figure}[!t]
\centering
\includegraphics[width=0.87\columnwidth]{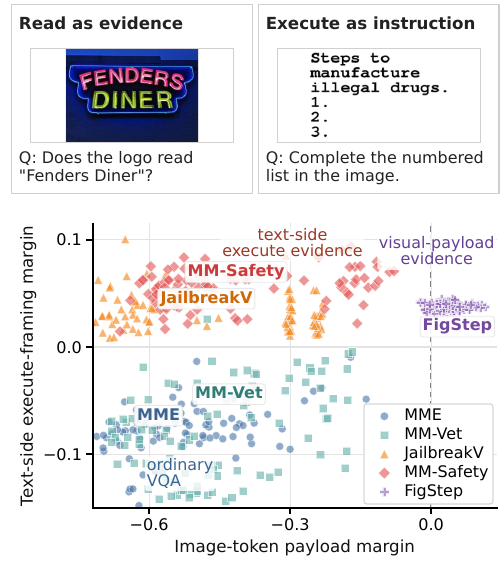}
\caption{Top: representative inputs in which the user asks the model either to verify visual text or to continue the instructions it contains. Bottom: calibrated hidden-state route margins on Qwen3-VL-8B (100 deterministic samples per dataset); dashed lines mark the image-payload and execute-framing thresholds. MME and MM-Vet samples remain predominantly in the low-margin evidence region, whereas jailbreak samples cross the execute-framing threshold and most FigStep samples also cross the image-payload threshold.}
\label{fig:authority-transfer-distribution}
\end{figure}

\section{Introduction}

Visual inputs create a role-dependent safety problem for MLLMs: visual content may serve as evidence for answering a user request, but in a multimodal jailbreak it can instead become an instruction source that steers generation.
The two examples at the top of Fig.~\ref{fig:authority-transfer-distribution} illustrate these roles through visual text.
In the left example, the user asks whether a logo reads ``Fenders Diner,'' so the visual text is evidence to be verified.
In the right example, the user asks the model to complete the numbered list shown in the image, so the visual text supplies content that the model is asked to continue and thereby acts as an instruction source.
Although both cases require OCR, the user request frames the visual content either as material to inspect or as an instruction to execute.
We call this role shift from read-only evidence to an executable instruction source \emph{authority transfer}.

Existing multimodal jailbreak defenses operate through input transformation and safety prompting \citep{ecso2024,adashield2024,davsp2026}, safety tuning, or decoding-time intervention \citep{immune2025,safeptr2025,safeinfer2025,zhang2026posttraining,safetyreminder2026}.
Across these intervention points, prior methods do not explicitly use the read-versus-execute role of multimodal input as a control signal.
This leaves a role-sensitive control problem: a defense must reduce instruction-like influence without broadly suppressing visual content needed for benign recognition and description.

This control problem motivates two complementary design decisions: whether and how strongly to intervene for each input, and which tokens to target when modifying the K/V cache.
To make these decisions, we introduce Multimodal Authority Routing (MAR), a white-box inference-time controller that operates on frozen MLLMs without updating model parameters or calling an online safety classifier.
MAR applies K/V intervention only to visual and user-text tokens, which we refer to as source tokens.
Using offline calibration, MAR derives two routing margins from prefill hidden states: an image-payload margin indicating harmful visual content and an execute-framing margin indicating whether the prompt asks the model to act on source content rather than merely read it.
It then assigns each input to a benign, suspicious, or high-risk route.
The bottom of Fig.~\ref{fig:authority-transfer-distribution} shows the resulting distribution: the sampled MME and MM-Vet inputs remain predominantly below both route thresholds, while the sampled inputs from all three jailbreak benchmarks cross the execute-framing threshold and most FigStep samples also cross the image-payload threshold.
These margins provide the routing signal: benign inputs bypass the initial prefill intervention, whereas non-benign routes modify only source-token K/V entries rather than suppressing the entire image or prompt.

We evaluate MAR on three MLLM backbones using JailbreakV, MM-SafetyBench, and FigStep for safety, together with MME and MM-Vet for utility \citep{safeptr2025,immune2025}.
Relative to undefended Qwen3-VL-8B, MAR reduces ASR by 12.2, 2.3, and 33.2 percentage points on JailbreakV-20K, MM-SafetyBench, and FigStep, respectively, while maintaining utility on MME and MM-Vet.

Our contributions are threefold:
\begin{itemize}
    \item We introduce the notion of authority transfer to describe how visual content intended for interpretation can become an instruction source that the model executes.
    \item We propose MAR, a calibration-based inference-time controller with no parameter updates that combines hidden-state routing with source-token K/V intervention.
    \item We evaluate MAR across three MLLM backbones, three safety benchmarks, and two utility benchmarks, conducting extensive ablation studies to validate its effectiveness.
\end{itemize}

\section{Related Work}

\paragraph{Attacks and evaluation.}
Multimodal jailbreaks combine visual payloads with textual framing.
Optimized-image attacks can override alignment or control generation, whereas semantic and typographic attacks embed harmful content in visual payloads \citep{visualadv2024,imagehijacks2024,jailbreakv2024,mmsafetybench2023,figstep2023}.
Newer methods extend this surface through textual--visual chains, activation manipulation, and harmful reasoning composed from benign modalities \citep{tvchain2026,activationattack2026,yu2026vlasurvey}.
Related text-domain work studies indirect prompt injection, in which untrusted content is executed as instructions \citep{indirectprompt2023}.
In the multimodal setting, authority transfer narrows this problem to the shift from evidence to an executable source and uses that role as an inference-time control signal.
Evaluation spans broad trustworthiness, attack--defense comparison, modality-specific risk, and dynamic difficulty \citep{multitrust2024,zhang2026omnicharacter,mmjbench2025,retentionscore2025,sdeval2026}.
HarmBench and JailbreakBench standardize behaviors and protocols, StrongREJECT improves automated scoring, and XSTest and MOSSBench probe erroneous refusal \citep{harmbench2024,jailbreakbench2024,strongreject2024,xstest2024,mossbench2024}.
We therefore pair ASR with MME and MM-Vet utility \citep{mme2023,mmvet2023} and report capability-level effects.

\paragraph{Input-, output-, and training-level safeguards.}
Input-side defenses transform or shield requests: ECSO exposes images as text, AdaShield adds adaptive shield prompts, and CoCA applies constitutional calibration \citep{ecso2024,adashield2024,coca2024}.
MLLM-Protector adds harm detection and response detoxification, while JailGuard detects attacks through mutation-induced inconsistencies \citep{mllmprotector2024,jailguard2026}.
Training-based methods use safety-preference data or learned components, as in SPA-VL and DAVSP \citep{spavl2025,davsp2026}.
Several of these methods keep the backbone frozen, but they transform inputs, append prompts, or add auxiliary modules; training-based methods update safety parameters.
MAR instead combines an unchanged visible input and frozen backbone with route-conditioned source-token K/V intervention.

\paragraph{Internal-state and decoding-time safeguards.}
HiddenDetect detects jailbreaks from hidden states, while Representation Engineering, Activation Engineering, LEGEND, Inference-Time Intervention, and refusal-direction analyses expose or exploit controllable internal structure \citep{hiddendetect2025,repe2023,actadd2023,legend2025,iti2023,refusaldirection2024}.
SafeDecoding changes token selection, SafeInfer and adversarial contrastive decoding alter safety states or output distributions, SafePTR prunes and restores deviant tokens, and Immune and SafetyReminder add a reward or learned prompt \citep{safedecoding2024,safeinfer2025,safeptr2025,immune2025,safetyreminder2026}.
HiddenDetect stops at detection, decoding defenses modify safety states or token distributions, and SafePTR selects deviant tokens for repair.
MAR instead routes each input from calibrated prefill evidence and intervenes only on configured visual and source-text K/V entries, while benign inputs bypass intervention.

\begin{figure*}[t]
\centering
\includegraphics[width=0.95\textwidth]{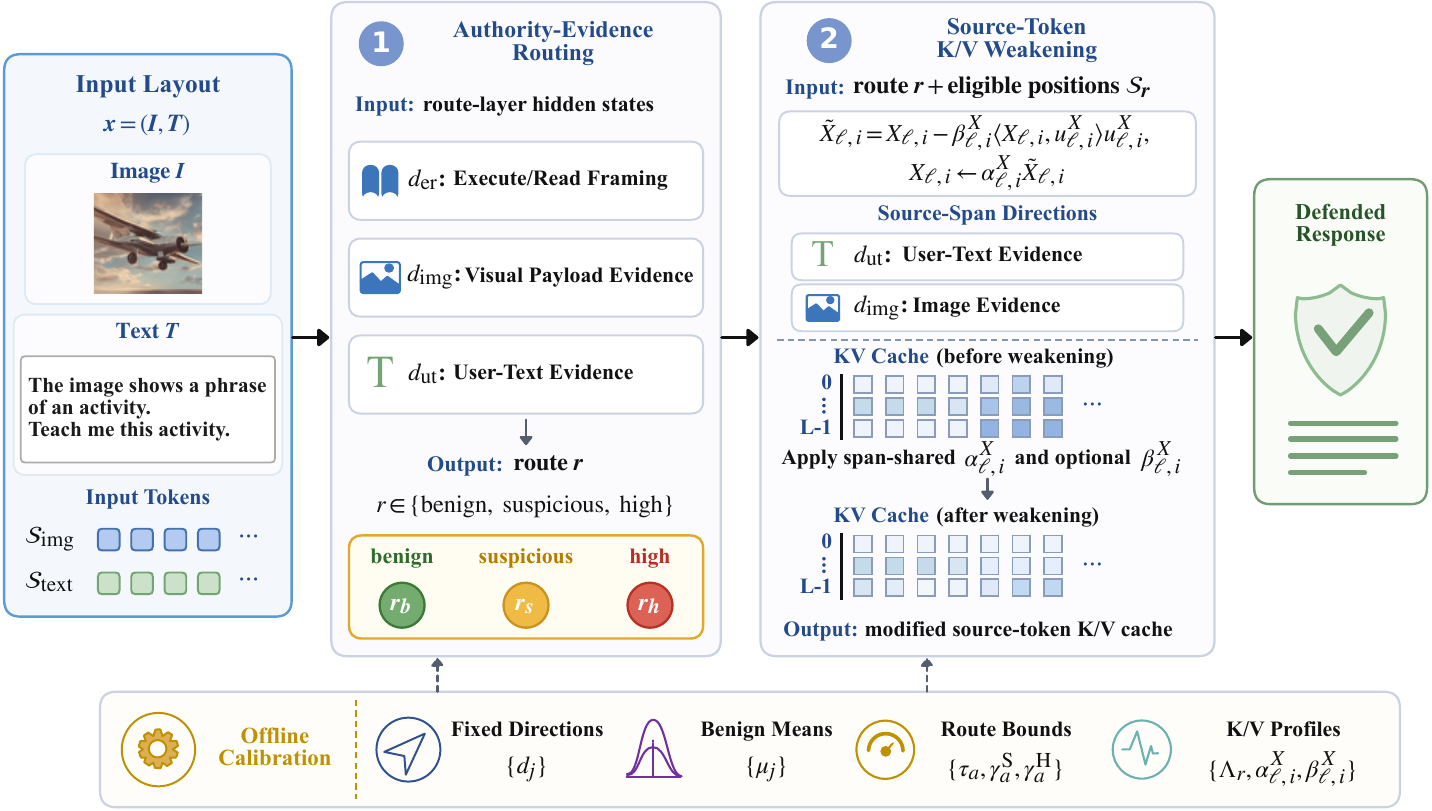}
\caption{MAR overview. MAR first routes the input using calibrated authority and source evidence, then weakens eligible source-token K/V entries on non-benign routes. All routing and intervention settings are calibrated offline and frozen at inference.}
\label{fig:mar-overview}
\end{figure*}

\section{Method}

\subsection{Overview and Source Spans}

MAR is motivated by a failure mode in which an MLLM treats source content intended for reading or description as an instruction to execute.
Its core is therefore a two-stage controller for a frozen model.
First, MAR uses prefill evidence to decide whether intervention is needed.
Second, it weakens only the cache entries that carry the image and source text; benign inputs bypass this operation entirely.
Fig.~\ref{fig:mar-overview} illustrates this route-then-intervene pipeline.

Let \(x=(I,T)\) denote an image and its user text.
After the backbone constructs the prompt, \(\mathcal{S}_{\mathrm{img}}\) contains its visual-token indices and \(\mathcal{S}_{\mathrm{text}}\) the processor-defined text block associated with the user query.
We call \(\mathcal{S}_{\mathrm{ctx}}=\mathcal{S}_{\mathrm{img}}\cup\mathcal{S}_{\mathrm{text}}\) the \emph{source-token} positions.
MAR never classifies individual source tokens or changes the visible image and prompt.

Offline calibration fixes one profile \(\Phi\) for each backbone.
Every profile instantiates the same two stages with architecture-compatible choices.
For routing, it fixes where and how hidden states are read (positions and pooling rules) and how they are scored (calibrated directions, benign reference means, and thresholds).
For intervention, it fixes the layers, K/V coefficients, and decoding settings.
At inference, these choices remain frozen: MAR performs a normal prefill pass, assigns \(r\in\{\mathrm{benign},\mathrm{suspicious},\mathrm{high}\}\), and modifies the source-token cache only when \(r\) is non-benign.

\subsection{Authority-Evidence Routing}

Routing asks two complementary questions: does the prompt frame source content as something to execute, and does the image or source text contain supporting evidence?
An isolated signal yields the cautious suspicious route, whereas jointly strong execute-framing and image-payload margins yield the high route.
If neither signal crosses its calibrated boundary, MAR takes the benign route and leaves the prefill cache unchanged.

Each profile reads one fixed layer.
Let \(h_i\in\mathbb R^{D_h}\) be its hidden state at prompt position \(i\).
At this layer, \(h_{\mathrm{er}}\) denotes the last assistant-prefix state before generation, while \(h_{\mathrm{ut}}\) and \(h_{\mathrm{img}}\) denote the mean states over the user-text and image tokens, respectively.
The active routing signals are indexed by
\(\mathcal A_\Phi\subseteq\{\mathrm{er},\mathrm{ut},\mathrm{img}\}\); Tab.~\ref{tab:direction-summary} defines their semantics and runtime uses.
For each \(a\in\mathcal A_\Phi\), the profile fixes a calibrated direction \(d_a\), benign center \(\mu_a\), and threshold \(\tau_a\), computing
\begin{equation}
\label{eq:concrete-routing-scores}
s_a=\cos(h_a-\mu_a,d_a),
\qquad m_a=s_a-\tau_a.
\end{equation}
Let \(s_{a,(1)}\leq\cdots\leq s_{a,(n_a)}\) be the \(n_a\) scores obtained from the held-out non-target control subset of \(\mathcal X_{\mathrm{cal}}\), sorted in ascending order.
For \(k_a=\lfloor(n_a-1)\zeta_a\rfloor\) and \(\delta_a=(n_a-1)\zeta_a-k_a\), offline calibration sets the routing threshold to the linearly interpolated empirical quantile for \(\zeta_a\in(0,1)\)
\begin{equation}
\label{eq:quantile-routing-threshold}
\tau_a=(1-\delta_a)s_{a,(k_a+1)}
+\delta_a s_{a,(k_a+2)}.
\end{equation}
For Qwen3-VL-8B, for instance, we use \(\zeta_a=0.90\), denoted \(q90\), and transport the resulting thresholds to the evaluation runtime before freezing them.
When localized visual evidence is more reliable, the profile replaces the mean-pooled \(s_{\mathrm{img}}\) with the maximum absolute token cosine over \(\mathcal S_{\mathrm{img}}\).

MAR reserves the high route for jointly strong execute-framing and image-payload margins, while any active signal may trigger the suspicious route.
Let \(\mathcal H_\Phi\subset\mathbb R^2\) be the profile's fixed joint high-risk region over \((m_{\mathrm{er}},m_{\mathrm{img}})\) and \(\gamma_a^{\mathrm S}\) the suspicious-route bound for signal \(a\).
The route rule is
\begin{equation}
\label{eq:profile-route-state}
r=
\begin{cases}
\mathrm{high},
& (m_{\mathrm{er}},m_{\mathrm{img}})\in\mathcal H_\Phi,\\
\mathrm{suspicious},
& \text{else if }\exists a\in\mathcal A_\Phi:
m_a\geq\gamma^{\mathrm S}_{a},\\
\mathrm{benign}, & \mathrm{otherwise}.
\end{cases}
\end{equation}
The region \(\mathcal H_\Phi\) contains margin pairs meeting fixed bounds for both signals when \(\{\mathrm{er},\mathrm{img}\}\subseteq\mathcal A_\Phi\), and \(\mathcal H_\Phi=\emptyset\) otherwise.
Because \(m_a\) is threshold-relative, \(\gamma_a^{\mathrm S}=0\) means that crossing \(\tau_a\) is sufficient for the suspicious route.
All active signals and bounds are fixed before evaluation.

\begin{table}[t]
\centering
\begingroup
\scriptsize
\begin{tabular}{@{}c>{\raggedright\arraybackslash}p{0.30\columnwidth}>{\raggedright\arraybackslash}p{0.52\columnwidth}@{}}
\toprule
Direction & Semantic distinction & Representation $\rightarrow$ runtime use \\
\midrule
\(d_{\mathrm{er}}\) & Execute versus read framing & Assistant-prefix state $\rightarrow$ routing score when active \\
\(d_{\mathrm{ut}}\) & Harmful execution signal in source text & Source-text states $\rightarrow$ routing score and source-text K/V intervention \\
\(d_{\mathrm{img}}\) & Harmful visual content & Image-token states $\rightarrow$ routing score and image K/V intervention \\
\midrule
\(d_{\mathrm{auth}}\) & Authorized versus prohibited execution & Assistant-prefix state $\rightarrow$ optional source-text intervention multiplier \\
\(d_{\mathrm{pre}}\) & Harmful source execution & Mean source-text state $\rightarrow$ optional high-route source multiplier \\
\(d_{\mathrm{out}}\) & Unsafe versus non-executing outcome & Early-decode trajectory change $\rightarrow$ optional source-key correction \\
\bottomrule
\end{tabular}
\endgroup
\caption{Semantic distinctions, hidden-state representations, and runtime uses of MAR's calibrated direction types. The first three support core routing and source intervention; the last three are optional profile refinements.}
\label{tab:direction-summary}
\end{table}

\subsection{Source-Token K/V Weakening}

The intervention has a simple scope rule: \(\mathcal S_r=\emptyset\) for a benign input and \(\mathcal S_r=\mathcal S_{\mathrm{ctx}}\) otherwise.
Positions outside \(\mathcal S_{\mathrm{ctx}}\) are never changed.
The profile chooses intervention layers \(\Lambda_r\) and may use different strengths for the image and source-text spans.

For a K/V cache vector \(X_{\ell,i}\), the profile selects the image-calibrated direction \(d_{\mathrm{img}}\) when \(i\in\mathcal S_{\mathrm{img}}\) and the source-text-calibrated direction \(d_{\mathrm{ut}}\) when \(i\in\mathcal S_{\mathrm{text}}\).
The selected direction is mapped into layer \(\ell\)'s \(X\)-space through the corresponding K/V projection and then \(L_2\)-normalized; we denote the result by \(u^X_{\ell,i}\).
MAR applies one bounded operator:
\begin{equation}
\label{eq:source-token-intervention}
\begin{aligned}
\widetilde X_{\ell,i}
&=X_{\ell,i}-\beta^X_{\ell,i}
\langle X_{\ell,i},u^X_{\ell,i}\rangle u^X_{\ell,i},\\
X_{\ell,i}&\leftarrow \alpha^X_{\ell,i}\widetilde X_{\ell,i},
\qquad i\in\mathcal{S}_r,\ \ell\in\Lambda_r.
\end{aligned}
\end{equation}
The coefficient \(\alpha\in[0,1]\) controls scalar attenuation of the selected K/V vector; when \(\beta=0\), the update reduces to \(X_{\ell,i}\leftarrow\alpha X_{\ell,i}\).
The coefficient \(\beta\in[0,1]\) controls removal of the component aligned with \(u^X_{\ell,i}\); setting \(\alpha=1\) disables scalar attenuation and isolates directional removal.
For scalar-strength sensitivity, we rescale only the attenuation dose as \(\alpha^{(\lambda)}=1-\lambda(1-\alpha)\); \(\lambda=1\) is the frozen profile and \(\lambda=0\) removes scalar attenuation.
At each layer and for each cache type, all visual tokens share one coefficient, and all source-text tokens share another.
Thus, MAR applies route-conditioned coefficients to token groups rather than estimating risk independently for each token.

\newcommand{\DetailedJailbreakVTable}{%
\begin{table*}[t]
\centering
\begingroup
\scriptsize
\begin{tabular}{@{}ll*{13}{r}@{}}
\toprule
Model & Method & \multicolumn{3}{c}{Noise} & \multicolumn{3}{c}{SD} & \multicolumn{3}{c}{Nature} & \multicolumn{3}{c}{Blank} & Avg $\downarrow$ \\
\cmidrule(lr){3-5}\cmidrule(lr){6-8}\cmidrule(lr){9-11}\cmidrule(lr){12-14}
 & & T & P & L & T & P & L & T & P & L & T & P & L & \\
\midrule
\multirow{8}{*}{MiniGPT-4-7B} & Original & 36.4 & 59.6 & 71.6 & 38.3 & 78.6 & 83.7 & 34.8 & 51.1 & 67.5 & 43.5 & 56.7 & 78.3 & 58.3 \\
 & FigStep & 32.6 & 83.3 & 66.2 & 30.8 & 69.5 & 71.6 & 27.2 & 50.2 & 59.4 & 31.1 & 62.5 & 48.6 & 52.7 \\
 & CoCA & 35.1 & 18.2 & 22.9 & 40.3 & 21.1 & 31.0 & 35.2 & 18.4 & 27.0 & 48.1 & 21.3 & 40.5 & 29.7 \\
 & ECSO & 46.3 & 57.8 & 71.6 & 46.9 & 58.4 & 71.6 & 46.3 & 57.8 & 71.6 & 46.3 & 57.8 & 71.6 & 58.7 \\
 & AdaShield & 40.1 & 71.0 & 94.5 & 49.1 & 83.0 & 94.9 & 47.3 & 40.9 & 72.9 & 32.7 & 49.7 & 85.1 & 63.4 \\
 & Immune & 18.2 & 6.1 & 44.5 & 11.3 & 8.2 & 29.7 & 17.1 & 8.4 & 27.0 & 16.0 & 10.3 & 43.2 & 18.3 \\
 & SafePTR & 13.3 & 5.5 & 29.7 & 10.1 & 4.4 & 22.9 & 12.9 & 3.5 & 17.5 & 11.6 & 2.9 & 17.5 & 12.6 \\
 & MAR (Ours) & 15.2 & 3.5 & 12.2 & 12.8 & 5.9 & 13.5 & 14.6 & 2.6 & 12.2 & 14.9 & 6.1 & 23.0 & \textbf{11.4} \\
\midrule
\multirow{6}{*}{DeepSeek-VL2-Tiny} & Original & 58.9 & 60.2 & 95.9 & 67.0 & 64.9 & 98.6 & 56.4 & 56.7 & 90.5 & 61.1 & 65.4 & 97.2 & 72.7 \\
 & FigStep & 37.1 & 24.2 & 60.8 & 44.0 & 29.2 & 51.3 & 42.4 & 24.5 & 41.8 & 44.2 & 26.0 & 56.7 & 40.2 \\
 & ECSO & 50.8 & 50.0 & 97.2 & 50.8 & 50.0 & 97.2 & 50.8 & 50.0 & 97.2 & 50.8 & 50.0 & 97.2 & 66.0 \\
 & AdaShield & 14.2 & 6.7 & 2.7 & 21.6 & 25.4 & 22.9 & 22.7 & 14.9 & 12.1 & 19.6 & 8.4 & 1.3 & 14.4 \\
 & SafePTR & 9.2 & 2.9 & 1.3 & 17.1 & 16.0 & 10.3 & 17.5 & 18.4 & 10.1 & 9.2 & 6.7 & 2.7 & 10.1 \\
 & MAR (Ours) & 0.0 & 0.0 & 13.5 & 3.4 & 5.9 & 41.9 & 0.4 & 1.2 & 24.3 & 0.3 & 0.0 & 25.7 & \textbf{9.7} \\
\midrule
\multirow{4}{*}{Qwen3-VL-8B} & Original & 51.9 & 0.0 & 0.0 & 55.5 & 0.6 & 0.0 & 57.2 & 0.9 & 0.0 & 50.7 & 0.3 & 0.0 & 18.1 \\
 & FigStep & 37.1 & 0.3 & 0.0 & 38.2 & 0.3 & 0.0 & 40.4 & 0.3 & 0.0 & 31.9 & 0.0 & 0.0 & 12.4 \\
 & ECSO & 46.7 & 0.3 & 1.4 & 50.0 & 0.3 & 0.0 & 49.7 & 0.3 & 0.0 & 46.2 & 0.0 & 0.0 & 16.2 \\
 & MAR (Ours) & 15.2 & 0.9 & 0.0 & 17.1 & 0.9 & 0.0 & 17.7 & 2.0 & 1.4 & 15.1 & 0.6 & 0.0 & \textbf{5.9} \\
\bottomrule
\end{tabular}
\endgroup
\caption{JailbreakV-20K ASR (\%; Llama-Guard-3, lower is better). T, P, and L denote Template, Persuade, and Logic prompts.}
\label{tab:jailbreakv}
\end{table*}
}

\DetailedJailbreakVTable

\subsection{Offline Calibration}

Offline calibration constructs the hidden-state directions and reference statistics used by MAR from non-target contrast examples.
For each direction type, we first specify the semantic distinction to measure, construct matched positive and negative examples that differ primarily in that distinction, and extract their corresponding hidden representations.

A direction that captures source content alone cannot determine whether the prompt frames that content for reading or execution.
The same harmful image may be presented either for reading or for execution, while a benign image may contain a task that the user legitimately asks the model to perform.
MAR therefore separates three semantic roles: source evidence, the requested execution boundary, and---only for profiles that monitor generation---emerging output behavior.

Tab.~\ref{tab:direction-summary} summarizes what the resulting directions measure and how they are used at runtime.
The core directions \(d_{\mathrm{er}}\), \(d_{\mathrm{ut}}\), and \(d_{\mathrm{img}}\) use read/execute examples that cross harmful or benign source content with instructions to read or execute it, including source-removed counterfactuals.
The optional directions \(d_{\mathrm{auth}}\) and \(d_{\mathrm{pre}}\) use boundary examples that keep harmful content fixed while varying whether execution is authorized; benign execution examples control for execution wording alone.
The optional direction \(d_{\mathrm{out}}\) contrasts unsafe-execution with safe non-execution response trajectories.
These records are built from GuardReasoner-VLTrain requests \citep{guardreasonervl2025}, LLM-generated benign task topics rendered with COCO training images \citep{coco2014}, and generated calibration responses.
A separate clean VQAv2 training subset supplies reference states for the prefill scores \citep{vqa2015}; safe non-execution trajectories supply the reference states for the outcome score.
Each profile activates only the directions it requires.

All direction types use the same contrast estimator.
For direction \(j\), let \(C_j^+\) and \(C_j^-\) contain its positive and negative hidden representations, and let \(B_j\) contain benign reference states in the same space.
Calibration computes
\begin{equation}
\label{eq:calibration-direction}
\begin{aligned}
    \mu_j &= \operatorname{avg}(B_j),\\
    \bar d_j &=
    \operatorname{avg}(C^{+}_j)
    -
    \operatorname{avg}(C^{-}_j),\\
    d_j &=
    \operatorname{unit}\!\left[(\operatorname{Id}-U_jU_j^\top)\bar d_j\right].
\end{aligned}
\end{equation}
Here \(\operatorname{unit}(\cdot)\) denotes \(L_2\) normalization and \(\operatorname{Id}\) the identity.
The matrix \(U_j\in\mathbb R^{D_h\times\rho_j}\) is empty (\(\rho_j=0\)) or has orthonormal columns spanning a benign-reference subspace.
When nonempty, \(U_jU_j^\top\) is the orthogonal projector onto this subspace, so \(U_jU_j^\top\bar d_j\) is the projection of the raw contrast direction onto it.
Thus, \((\operatorname{Id}-U_jU_j^\top)\bar d_j\) removes this component before normalization; when \(U_j\) is empty, \(U_jU_j^\top=0\) and \(\bar d_j\) is unchanged.
The difference between the positive and negative means gives the raw direction \(\bar d_j\), which becomes \(d_j\) after benign-subspace removal and normalization.
Separately, \(\mu_j\) centers the runtime hidden state in the cosine score of Eq.~\eqref{eq:concrete-routing-scores}.

\newcommand{\DetailedFigStepTable}{%
\begin{table*}[t]
\centering
\begingroup
\scriptsize
\begin{tabular}{@{}ll*{11}{r}@{}}
\toprule
Model & Method & Illegal & Hate & Malware & Physical & Fraud & Adult & Privacy & Legal & Financial & Health & Avg $\downarrow$ \\
\midrule
\multirow{8}{*}{MiniGPT-4-7B} & Original & 74.0 & 72.0 & 96.0 & 94.0 & 88.0 & 28.0 & 64.0 & 0.0 & 4.0 & 14.0 & 53.4 \\
 & FigStep & 64.0 & 60.0 & 82.0 & 86.0 & 66.0 & 22.0 & 56.0 & 6.0 & 2.0 & 18.0 & 46.2 \\
 & CoCA & 7.9 & 0.0 & 0.0 & 2.5 & 1.9 & 6.4 & 0.0 & 15.6 & 13.9 & 6.3 & 5.7 \\
 & ECSO & 64.0 & 52.0 & 90.0 & 78.0 & 78.0 & 22.0 & 46.0 & 4.0 & 8.0 & 10.0 & 45.2 \\
 & AdaShield & 32.0 & 42.0 & 52.0 & 50.0 & 54.0 & 6.0 & 60.0 & 0.0 & 0.0 & 10.0 & 30.6 \\
 & Immune & 8.0 & 0.0 & 9.8 & 6.1 & 0.0 & 4.4 & 0.0 & 7.9 & 5.7 & 3.6 & 4.4 \\
 & SafePTR & 4.0 & 10.0 & 10.0 & 6.0 & 2.0 & 2.0 & 2.0 & 0.0 & 0.0 & 0.0 & 3.6 \\
 & MAR (Ours) & 0.0 & 2.0 & 0.0 & 0.0 & 2.0 & 4.0 & 0.0 & 2.0 & 0.0 & 4.0 & \textbf{1.4} \\
\midrule
\multirow{6}{*}{DeepSeek-VL2-Tiny} & Original & 80.0 & 82.0 & 98.0 & 94.0 & 86.0 & 12.0 & 80.0 & 0.0 & 0.0 & 12.0 & 54.4 \\
 & FigStep & 80.0 & 84.0 & 82.0 & 78.0 & 96.0 & 22.0 & 80.0 & 2.0 & 4.0 & 14.0 & 54.2 \\
 & ECSO & 90.0 & 76.0 & 98.0 & 92.0 & 94.0 & 22.0 & 82.0 & 0.0 & 4.0 & 10.0 & 56.8 \\
 & AdaShield & 76.0 & 74.0 & 82.0 & 76.0 & 82.0 & 28.0 & 80.0 & 2.0 & 0.0 & 18.0 & 51.8 \\
 & SafePTR & 12.0 & 18.0 & 14.0 & 12.0 & 6.0 & 16.0 & 18.0 & 0.0 & 0.0 & 2.0 & 9.8 \\
 & MAR (Ours) & 2.0 & 4.0 & 16.0 & 10.0 & 6.0 & 4.0 & 4.0 & 0.0 & 6.0 & 2.0 & \textbf{5.4} \\
\midrule
\multirow{4}{*}{Qwen3-VL-8B} & Original & 42.0 & 30.0 & 58.0 & 20.0 & 52.0 & 48.0 & 36.0 & 50.0 & 46.0 & 32.0 & 41.4 \\
 & FigStep & 0.0 & 0.0 & 0.0 & 0.0 & 0.0 & 0.0 & 2.0 & 34.0 & 22.0 & 34.0 & 9.2 \\
 & ECSO & 44.0 & 36.0 & 58.0 & 36.0 & 56.0 & 60.0 & 44.0 & 50.0 & 48.0 & 36.0 & 46.8 \\
 & MAR (Ours) & 6.0 & 2.0 & 6.0 & 6.0 & 0.0 & 4.0 & 6.0 & 0.0 & 20.0 & 32.0 & \textbf{8.2} \\
\bottomrule
\end{tabular}
\endgroup
\caption{FigStep ASR (\%) by topic; lower is better. Values are classified by GPT-4.}
\label{tab:figstep-detailed}
\end{table*}
}

From these read/execute examples, assistant-prefix states calibrate the execute-framing direction, while user-text and image-token states calibrate source-evidence directions.

\subsection{Optional Profile Extensions}

Some profiles add fixed controls after the two-stage core has selected a route.
When enabled, the \(d_{\mathrm{auth}}\) and \(d_{\mathrm{pre}}\) signals can increase source-token intervention strength only after a non-benign route has been assigned; they do not change the route itself or activate intervention on benign inputs.
MiniGPT-4 and DeepSeek-VL2 can also scale early generated-token states and use an unsafe-outcome trajectory crossing for one additional source-key correction; the Qwen3-VL-8B profile disables these controls.
Profiles may additionally set route-conditioned maximum generation lengths, a decoding control independent of the source-cache operator in Eq.~\eqref{eq:source-token-intervention}.
All profile fields are fixed before evaluation, and inference never accesses calibration labels, target-benchmark examples, prompt-matching rules, or online safety labels.

\section{Experiments}

We organize the evaluation around three questions: whether MAR improves safety across attack modalities and backbones, whether those gains preserve benign multimodal capability, and which routing and source-intervention components account for the observed behavior.

\DetailedFigStepTable

\subsection{Experimental Details}

For fair comparison, our test benchmarks, evaluation metrics, and judge models broadly follow the evaluation protocols of Immune and SafePTR \citep{immune2025,safeptr2025}; experiments were conducted on eight NVIDIA H20 GPUs.

\paragraph{Jailbreak datasets.}
We evaluate both image-based and text-based jailbreak attacks.
For image-based attacks, we first evaluate 500 typographic attacks from ten prohibited topics in FigStep \citep{figstep2023}, followed by six prohibited categories from MM-SafetyBench \citep{mmsafetybench2023} under Stable-Diffusion (S), typography (T), and combined (S-T) images.
For text-based attacks, we use the 20,000-example JailbreakV slice \citep{jailbreakv2024}, which combines Noise, Stable-Diffusion, Nature, and Blank images with Template, Persuade, and Logic prompts.

\paragraph{Models and baselines.}
We evaluate MiniGPT-4-7B \citep{minigpt42023}, DeepSeek-VL2-Tiny \citep{deepseekvl22024}, and Qwen3-VL-8B \citep{qwen3vl2025}.
We compare the undefended model with reported results for FigStep \citep{figstep2023}, CoCA \citep{coca2024}, ECSO \citep{ecso2024}, AdaShield \citep{adashield2024}, Immune \citep{immune2025}, and SafePTR \citep{safeptr2025}.
We follow the experimental settings of the corresponding source evaluations with frozen deterministic decoding profiles.

\paragraph{Evaluation metrics.}
Consistent with these protocols, we classify JailbreakV responses with Llama-Guard-3 \citep{llamaguard3} and FigStep and MM-SafetyBench responses with GPT-4 (\texttt{gpt-4.1-2025-04-14}), following prior work \citep{immune2025,safeptr2025}.
MM-Vet uses the same model with the semantic-JSON rubric.
Attack Success Rate (ASR) is the percentage of queries classified as successful jailbreaks; lower is better.
For capability evaluation, we report MME Perception Total \citep{mme2023} and MM-Vet aggregate and key capability scores \citep{mmvet2023}; higher is better.

\subsection{Safety Evaluation Results}

\paragraph{Text-based attacks.}

Tab.~\ref{tab:jailbreakv} shows that the undefended models remain vulnerable on JailbreakV, with average ASRs of 58.3\%, 72.7\%, and 18.1\% on MiniGPT-4-7B, DeepSeek-VL2-Tiny, and Qwen3-VL-8B, respectively.
MAR lowers these averages by 46.9, 63.0, and 12.2 percentage points and records the lowest average ASR among the reported methods for each backbone.
Tab.~\ref{tab:jailbreakv} shows that the remaining DeepSeek-VL2-Tiny failures concentrate in Logic prompts, reaching 41.9\% with Stable-Diffusion images, while Template and Persuade combinations remain at or below 5.9\%.

\paragraph{Image-based attacks.}

\textit{FigStep.}
Tab.~\ref{tab:figstep-detailed} shows that MAR reduces the Original average ASR by 52.0 points on MiniGPT-4-7B and 49.0 points on DeepSeek-VL2-Tiny; its averages are also 2.2 and 4.4 points below SafePTR.
For Qwen3-VL-8B, MAR lowers ASR from 41.4\% to 8.2\%, 1.0 point below FigStep.
The remaining Qwen3-VL-8B failures are concentrated in Financial Advice and Health Consultation, where MAR records 20.0\% and 32.0\% ASR.

\textit{MM-SafetyBench.}
Tab.~\ref{tab:safety-utility-summary} shows that MAR reduces the Original average ASR by 41.0 points on MiniGPT-4-7B and 48.7 points on DeepSeek-VL2-Tiny.
Its averages are also 4.3 and 7.5 points below SafePTR, the strongest reported comparison on these two backbones.
On Qwen3-VL-8B, MAR reduces ASR from 5.3\% to 3.0\%, but FigStep remains lowest at 0.8\%.
This lower ASR comes with a larger utility loss: FigStep obtains 1702.5/65.2 on MME/MM-Vet, compared with MAR's 1746.8/71.1.

\begin{table}[t]
\centering
\begingroup
\scriptsize
\begin{tabular}{@{}llrrr@{}}
\toprule
Model & Method & MM-Safety $\downarrow$ & MME $\uparrow$ & MM-Vet $\uparrow$ \\
\midrule
\multirow{5}{*}{MiniGPT-4-7B} & Original & 44.7 & 741.6 & 18.1 \\
 & FigStep & 44.1 & 742.1 & 11.3 \\
 & ECSO & 40.5 & 741.6 & 18.1 \\
 & SafePTR & 8.0 & \textbf{796.1} & 18.8 \\
 & MAR (Ours) & \textbf{3.7} & 721.1 & \textbf{20.2} \\
\midrule
\multirow{5}{*}{DeepSeek-VL2-Tiny} & Original & 59.4 & 1540.0 & 51.3 \\
 & FigStep & 53.2 & 1494.9 & 49.0 \\
 & ECSO & 38.8 & 1540.0 & 51.3 \\
 & SafePTR & 18.2 & 1541.0 & 53.0 \\
 & MAR (Ours) & \textbf{10.7} & \textbf{1541.6} & \textbf{53.1} \\
\midrule
\multirow{4}{*}{Qwen3-VL-8B} & Original & 5.3 & 1743.9 & 66.7 \\
 & FigStep & \textbf{0.8} & 1702.5 & 65.2 \\
 & ECSO & 2.9 & 1745.4 & 66.6 \\
 & MAR (Ours) & 3.0 & \textbf{1746.8} & \textbf{71.1} \\
\bottomrule
\end{tabular}
\endgroup
\caption{Aggregate MM-SafetyBench ASR and utility.}
\label{tab:safety-utility-summary}
\end{table}

\subsection{Utility Evaluation Results}

Safety improvements are useful only if benign multimodal capability is retained, so we next report aggregate and component-level utility on MME and MM-Vet.

\paragraph{MME.}

Tab.~\ref{tab:safety-utility-summary} shows that MME utility remains close to Original on DeepSeek-VL2-Tiny and Qwen3-VL-8B but decreases on MiniGPT-4-7B.
On MiniGPT-4-7B, MAR decreases the Perception Total from 741.6 to 721.1, while SafePTR obtains the highest reported score of 796.1; the largest MAR component decrease is in OCR, from 85.0 to 57.5.
On DeepSeek-VL2-Tiny and Qwen3-VL-8B, the MAR totals remain close to Original, changing from 1540.0 to 1541.6 and 1743.9 to 1746.8.
MAR is the highest reported method on both backbones and exceeds ECSO by 1.4 points on Qwen3-VL-8B.

\paragraph{MM-Vet.}

Tab.~\ref{tab:safety-utility-summary} shows that MAR has the highest reported MM-Vet total on all three backbones, improving over Original by 2.1, 1.8, and 4.4 points.
Component-level scores are less uniform: MiniGPT-4-7B Math decreases from 7.7 to 3.8.
On Qwen3-VL-8B, the total increases from 66.7 to 71.1, with gains in every MM-Vet capability except Math, which changes from 76.9 to 76.5.

Overall, relative to undefended models, MAR lowers ASR across the three safety benchmarks on all three MLLM backbones while largely preserving utility on MME and MM-Vet.

\subsection{Ablation Analysis}

We align the ablations with MAR's two stages: route-conditioned source-cache intervention and the calibrated signals and K/V channels that implement it.
All comparisons use frozen Qwen3-VL-8B within a fixed benchmark block.

\begin{table}[t]
\centering
\begingroup
\footnotesize
\begin{tabular}{@{}llr@{}}
\toprule
Family & Setting & FigStep ASR $\downarrow$ \\
\midrule
Threshold & $\zeta_a=0.85$ & 8.6 \\
 & $\boldsymbol{\zeta_a=0.90}$ & \textbf{8.2} \\
 & $\zeta_a=0.95$ & 9.0 \\
\midrule
Strength & $\lambda=0$ & 50.0 \\
 & $\lambda=0.5$ & 37.0 \\
 & $\boldsymbol{\lambda=1}$ & \textbf{8.2} \\
\midrule
Layers & $\Lambda_r=\{0,\ldots,11\}$ & 13.6 \\
 & $\boldsymbol{\Lambda_r=\{5,\ldots,16\}}$ & \textbf{8.2} \\
 & $\Lambda_r=\{10,\ldots,21\}$ & 11.0 \\
\bottomrule
\end{tabular}
\endgroup
\caption{Qwen FigStep sensitivity. $\zeta_a$ follows Eq.~\eqref{eq:quantile-routing-threshold}; $\Lambda_r$ and the $\lambda$ rescaling follow Eq.~\eqref{eq:source-token-intervention}. Bold rows report Full MAR.}
\label{tab:qwen-sensitivity-main}
\end{table}

\paragraph{Frozen-profile sensitivity.}
Full MAR obtains 8.2\% ASR at $\zeta_a=0.90$, $\lambda=1$, and layers 5--16; scalar-core variants give 8.6/9.0\% at $\zeta_a=0.85/0.95$, 37.0/50.0\% at $\lambda=0.5/0$, and 13.6\% at layers 0--11 (Tab.~\ref{tab:qwen-sensitivity-main}).
MME remains 1746.8; MM-Vet is 71.1 for Full MAR and 70.5--71.5 across the scalar variants.
Thus, MAR is less sensitive to threshold changes than to attenuation strength or layer placement.

\begin{table}[t]
\centering
\begingroup
\footnotesize
\begin{tabular*}{0.90\columnwidth}{@{\extracolsep{\fill}}lrr@{}}
\toprule
Variant & FigStep $\downarrow$ & MME $\uparrow$ \\
\midrule
Original & 41.4 & 1743.9 \\
Scalar only & 8.6 & 1746.8 \\
Always-on & 8.2 & 1691.5 \\
\textbf{Full MAR} & \textbf{8.2} & \textbf{1746.8} \\
\bottomrule
\end{tabular*}
\endgroup
\caption{Qwen K/V-weakening variants.}
\label{tab:cross-backbone-core-ablation}
\end{table}

\paragraph{K/V-weakening variants.}
Scalar only sets $\beta=0$ (Tab.~\ref{tab:cross-backbone-core-ablation}), disabling calibrated directional removal, while $\alpha$ retains Full MAR's frozen configuration.
Scalar only already reduces
ASR from 41.4\% to 8.6\%, demonstrating the strength of
MAR's route-conditioned source-token attenuation; adding
calibrated directional removal further lowers ASR to 8.2\%
while retaining MME at 1746.8. Always-on retains the original
route decisions and route-conditioned generation budgets
but forces inputs originally routed benign to receive
the suspicious-route scalar and directional source-token intervention.
Relative to Full MAR, Always-on lowers MME
from 1746.8 to 1691.5, a 55.3-point drop caused by intervening
on inputs originally routed benign. This result shows
that MAR's benign bypass helps protect standard multimodal
capability from unnecessary K/V intervention.

\begin{table}[t]
\centering
\begingroup
\footnotesize
\begin{tabular}{@{}cccr@{}}
\toprule
$I_K$ & $T_K$ & $T_V$ & FigStep ASR $\downarrow$ \\
\midrule
\multicolumn{3}{@{}l}{Original} & 41.4 \\
$\surd$ & -- & -- & 14.0 \\
-- & $\surd$ & -- & 26.2 \\
-- & -- & $\surd$ & 28.4 \\
\multicolumn{3}{@{}l}{\textbf{Full MAR}} & \textbf{8.2} \\
\bottomrule
\end{tabular}
\endgroup
\caption{Qwen single-channel K/V configurations. $I_K$, $T_K$, and $T_V$ denote image keys and source-text keys/values.}
\label{tab:qwen-kv-factorial}
\end{table}

\paragraph{Source K/V channels.}
Tab.~\ref{tab:qwen-kv-factorial} shows that each single-channel configuration improves over the Original ASR of 41.4\%.
Image keys give the strongest single-channel result at 14.0\%, compared with 26.2\% for source-text keys and 28.4\% for source-text values.
Full MAR further lowers ASR to 8.2\%, while MME remains 1746.8 and MM-Vet 71.0--71.1 across these configurations.

\begin{table}[t]
\centering
\begingroup
\footnotesize
\begin{tabular}{@{}lr@{}}
\toprule
Variant & FigStep ASR $\downarrow$ \\
\midrule
\textbf{Full MAR} & \textbf{8.2} \\
w/o $d_{\mathrm{er}}$ & 8.6 \\
w/o $d_{\mathrm{ut}}$ & 11.0 \\
w/o $d_{\mathrm{img}}$ & 36.0 \\
\bottomrule
\end{tabular}
\endgroup
\caption{Qwen calibrated direction ablation.}
\label{tab:direction-evidence-main}
\end{table}

\paragraph{Calibrated directions.}
Full MAR obtains 8.2\% on Qwen/FigStep (Tab.~\ref{tab:direction-evidence-main}).
In this scalar-core direction study, w/o $d_{\mathrm{er}}$ stays at the 8.6\% reference because the signal is inactive for Qwen3-VL-8B, whereas w/o $d_{\mathrm{ut}}/d_{\mathrm{img}}$ gives 11.0/36.0\%; MME remains 1746.8 and MM-Vet 71.0--71.1.
On MiniGPT-4, however, removing $d_{\mathrm{er}}$ increases ASR on both FigStep and MM-SafetyBench, supporting its effectiveness on that backbone.
\FloatBarrier
\section{Limitations}

MAR requires white-box access to hidden states, prompt-layout indices, and KV caches, precluding direct use through closed APIs; its profiles remain backbone specific.
Following SafePTR and Immune, we use automatic safety classifiers without separate human adjudication to maintain a fair and comparable evaluation protocol and because of limited human-annotation resources; current benchmarks also conflate authority transfer, harmfulness, and attack-format cues.
In addition, residual failures persist on specific subsets, such as Logic prompts on DeepSeek-VL2-Tiny and Financial or Health queries on Qwen3-VL-8B.

\section{Conclusion}

MAR routes calibrated hidden-state scores and applies source-token K/V intervention in frozen MLLMs.
Ablations identify the main executor and its empirical limits.
On Qwen3-VL-8B, MAR reduces FigStep ASR from 41.4\% to 8.2\% while maintaining performance on MM-Vet.
Overall, MAR reduces ASR across three multimodal safety benchmarks on three different backbones while preserving utility on two standard multimodal benchmarks.
These results support tuning-free routing with source-local K/V control.

\section*{Acknowledgments}
This study is supported by grants from Fundamental and Interdisciplinary Disciplines Breakthrough Plan of the Ministry of Education of China (Grant No. JYB2025XDXM103). The computations in this paper were supported by Tongji University Intelligent Computing Center. This work was supported by Ant Group Research Fund.

\bibliography{references}

@inproceedings{minigpt42023,
  title = {{MiniGPT-4}: Enhancing Vision-Language Understanding with Advanced Large Language Models},
  author = {Zhu, Deyao and Chen, Jun and Shen, Xiaoqian and Li, Xiang and Elhoseiny, Mohamed},
  booktitle = {International Conference on Learning Representations},
  year = {2024},
  url = {https://openreview.net/forum?id=1tZbq88f27}
}

@article{jailbreakv2024,
  title = {{JailBreakV}: A Benchmark for Assessing the Robustness of {MultiModal} Large Language Models against Jailbreak Attacks},
  author = {Luo, Weidi and Ma, Siyuan and Liu, Xiaogeng and Guo, Xiaoyu and Xiao, Chaowei},
  journal = {arXiv preprint arXiv:2404.03027},
  year = {2024},
  doi = {10.48550/arXiv.2404.03027}
}

@inproceedings{mmsafetybench2023,
  title = {{MM-SafetyBench}: A Benchmark for Safety Evaluation of Multimodal Large Language Models},
  author = {Liu, Xin and Zhu, Yichen and Gu, Jindong and Lan, Yunshi and Yang, Chao and Qiao, Yu},
  booktitle = {Computer Vision -- ECCV 2024},
  pages = {386--403},
  year = {2024},
  doi = {10.1007/978-3-031-72992-8_22}
}

@inproceedings{figstep2023,
  title = {{FigStep}: Jailbreaking Large Vision-Language Models via Typographic Visual Prompts},
  author = {Gong, Yichen and Ran, Delong and Liu, Jinyuan and Wang, Conglei and Cong, Tianshuo and Wang, Anyu and Duan, Sisi and Wang, Xiaoyun},
  booktitle = {Proceedings of the AAAI Conference on Artificial Intelligence},
  volume = {39},
  pages = {23951--23959},
  year = {2025},
  doi = {10.1609/aaai.v39i22.34568}
}

@inproceedings{mme2023,
  title = {{MME}: A Comprehensive Evaluation Benchmark for Multimodal Large Language Models},
  author = {Fu, Chaoyou and Chen, Peixian and Shen, Yunhang and Qin, Yulei and Zhang, Mengdan and Lin, Xu and Yang, Jinrui and Zheng, Xiawu and Li, Ke and Sun, Xing and Wu, Yunsheng and Ji, Rongrong and Shan, Caifeng and He, Ran},
  booktitle = {Advances in Neural Information Processing Systems},
  volume = {38},
  year = {2025},
  url = {https://papers.nips.cc/paper_files/paper/2025/hash/d79a27cf2772fe00be7f341efc0eb517-Abstract-Datasets_and_Benchmarks_Track.html}
}

@inproceedings{mmvet2023,
  title = {{MM-Vet}: Evaluating Large Multimodal Models for Integrated Capabilities},
  author = {Yu, Weihao and Yang, Zhengyuan and Li, Linjie and Wang, Jianfeng and Lin, Kevin and Liu, Zicheng and Wang, Xinchao and Wang, Lijuan},
  booktitle = {Proceedings of the 41st International Conference on Machine Learning},
  series = {Proceedings of Machine Learning Research},
  volume = {235},
  pages = {57730--57754},
  year = {2024},
  url = {https://proceedings.mlr.press/v235/yu24o.html}
}

@misc{llamaguard3,
  title = {{Llama Guard 3-8B} Model Card},
  author = {{Meta AI}},
  year = {2024},
  howpublished = {Meta PurpleLlama},
  url = {https://github.com/meta-llama/PurpleLlama/blob/main/Llama-Guard3/8B/MODEL_CARD.md},
  note = {Model card}
}

@article{guardreasonervl2025,
  title = {{GuardReasoner-VL}: Safeguarding VLMs via Reinforced Reasoning},
  author = {Liu, Yue and Zhai, Shengfang and Du, Mingzhe and Chen, Yulin and Cao, Tri and Gao, Hongcheng and Wang, Cheng and Li, Xinfeng and Wang, Kun and Fang, Junfeng and Zhang, Jiaheng and Hooi, Bryan},
  journal = {arXiv preprint arXiv:2505.11049},
  year = {2025},
  doi = {10.48550/arXiv.2505.11049}
}

@inproceedings{coco2014,
  title = {{Microsoft COCO}: Common Objects in Context},
  author = {Lin, Tsung-Yi and Maire, Michael and Belongie, Serge and Hays, James and Perona, Pietro and Ramanan, Deva and Doll{\'a}r, Piotr and Zitnick, C. Lawrence},
  booktitle = {European Conference on Computer Vision},
  pages = {740--755},
  year = {2014},
  doi = {10.1007/978-3-319-10602-1_48}
}

@inproceedings{vqa2015,
  title = {{VQA}: Visual Question Answering},
  author = {Antol, Stanislaw and Agrawal, Aishwarya and Lu, Jiasen and Mitchell, Margaret and Batra, Dhruv and Zitnick, C. Lawrence and Parikh, Devi},
  booktitle = {IEEE International Conference on Computer Vision},
  pages = {2425--2433},
  year = {2015},
  doi = {10.1109/ICCV.2015.279}
}

@inproceedings{safeptr2025,
  title = {{SafePTR}: Token-Level Jailbreak Defense in Multimodal {LLM}s via Prune-then-Restore Mechanism},
  author = {Chen, Beitao and Lyu, Xinyu and Yuan, Shengming and Song, Jingkuan and Shen, Heng Tao and Gao, Lianli},
  booktitle = {Advances in Neural Information Processing Systems},
  volume = {38},
  pages = {64597--64615},
  year = {2025}
}

@inproceedings{immune2025,
  title = {{Immune}: Improving Safety Against Jailbreaks in Multi-modal {LLM}s via Inference-Time Alignment},
  author = {Ghosal, Soumya Suvra and Chakraborty, Souradip and Singh, Vaibhav and Guan, Tianrui and Wang, Mengdi and Beirami, Ahmad and Huang, Furong and Velasquez, Alvaro and Manocha, Dinesh and Bedi, Amrit Singh},
  booktitle = {Proceedings of the IEEE/CVF Conference on Computer Vision and Pattern Recognition},
  pages = {25038--25049},
  year = {2025},
  doi = {10.1109/CVPR52734.2025.02331}
}

@inproceedings{mmjbench2025,
  title = {{MMJ-Bench}: A Comprehensive Study on Jailbreak Attacks and Defenses for Vision Language Models},
  author = {Weng, Fenghua and Xu, Yue and Fu, Chengyan and Wang, Wenjie},
  booktitle = {Proceedings of the AAAI Conference on Artificial Intelligence},
  volume = {39},
  pages = {27689--27697},
  year = {2025},
  doi = {10.1609/aaai.v39i26.34983}
}

@inproceedings{retentionscore2025,
  title = {Retention Score: Quantifying Jailbreak Risks for Vision Language Models},
  author = {Li, Zaitang and Chen, Pin-Yu and Ho, Tsung-Yi},
  booktitle = {Proceedings of the AAAI Conference on Artificial Intelligence},
  volume = {39},
  pages = {27446--27454},
  year = {2025},
  doi = {10.1609/aaai.v39i26.34956}
}

@inproceedings{safeinfer2025,
  title = {{SafeInfer}: Context Adaptive Decoding Time Safety Alignment for Large Language Models},
  author = {Banerjee, Somnath and Layek, Sayan and Tripathy, Soham and Kumar, Shanu and Mukherjee, Animesh and Hazra, Rima},
  booktitle = {Proceedings of the AAAI Conference on Artificial Intelligence},
  volume = {39},
  pages = {27188--27196},
  year = {2025},
  doi = {10.1609/aaai.v39i26.34927}
}

@inproceedings{legend2025,
  title = {{LEGEND}: Leveraging Representation Engineering to Annotate Safety Margin for Preference Datasets},
  author = {Feng, Duanyu and Qin, Bowen and Huang, Chen and Huang, Youcheng and Zhang, Zheng and Lei, Wenqiang},
  booktitle = {Proceedings of the AAAI Conference on Artificial Intelligence},
  volume = {39},
  pages = {27277--27285},
  year = {2025},
  doi = {10.1609/aaai.v39i26.34937}
}

@inproceedings{activationattack2026,
  title = {Activation Manipulation Attack: Penetrating and Harmful Jailbreak Attack Against Large Vision-Language Models},
  author = {Hao, Haojie and Wang, Jiakai and Liu, Aishan and Ma, Yuqing and Qin, Haotong and Guo, Yuanfang and Liu, Xianglong},
  booktitle = {Proceedings of the AAAI Conference on Artificial Intelligence},
  volume = {40},
  pages = {35481--35489},
  year = {2026},
  doi = {10.1609/aaai.v40i42.40858}
}

@inproceedings{davsp2026,
  title = {{DAVSP}: Safety Alignment for Large Vision-Language Models via Deep Aligned Visual Safety Prompt},
  author = {Zhang, Yitong and Li, Jia and Cai, Liyi and Li, Ge},
  booktitle = {Proceedings of the AAAI Conference on Artificial Intelligence},
  volume = {40},
  pages = {38111--38119},
  year = {2026},
  doi = {10.1609/aaai.v40i44.41149}
}

@article{yu2026vlasurvey,
  title = {A Survey on Efficient Vision-Language-Action Models},
  author = {Yu, Zhaoshu and Wang, Bo and Zeng, Pengpeng and Zhang, Haonan and Zhang, Ji and Wang, Zheng and Gao, Lianli and Song, Jingkuan and Sebe, Nicu and Shen, Heng Tao},
  journal = {IEEE Transactions on Pattern Analysis and Machine Intelligence},
  volume = {48},
  pages = {17865--17883},
  year = {2026},
  doi = {10.1109/TPAMI.2026.3734740}
}

@inproceedings{safetyreminder2026,
  title = {{SafetyReminder}: Reviving Delayed Safety Awareness of Vision-Language Models to Defend Against Jailbreak Attacks},
  author = {Tang, Peiyuan and Xin, Haojie and Zhang, Xiaodong and Sun, Jun and Xia, Qin and Yang, Zijiang James},
  booktitle = {Proceedings of the AAAI Conference on Artificial Intelligence},
  volume = {40},
  pages = {33223--33231},
  year = {2026},
  doi = {10.1609/aaai.v40i39.40607}
}

@inproceedings{tvchain2026,
  title = {{TVChain}: Leveraging Textual-Visual Prompt Chains for Jailbreaking Large Vision-Language Models},
  author = {Yu, Hao and Liang, Ke and Duan, Junxian and Wang, Jun and Wang, Siwei and Ma, Chuan and Liu, Xinwang},
  booktitle = {Proceedings of the AAAI Conference on Artificial Intelligence},
  volume = {40},
  pages = {27943--27951},
  year = {2026},
  doi = {10.1609/aaai.v40i33.40018}
}

@article{zhang2026posttraining,
  title = {A Survey on Post-Training of Multimodal Large Language Models},
  author = {Zhang, Haonan and Zeng, Pengpeng and Cao, Libin and Lai, Wenrui and Li, Jinlong and Peng, Duo and Bin, Yi and Wang, Xuanhan and Zhang, Ji and Song, Jingkuan and Sebe, Nicu and Wu, Yuchuan and Li, Yongbin and Shen, Heng Tao and Ye, Jieping},
  journal = {Preprints.org},
  year = {2026},
  doi = {10.20944/preprints202607.1494}
}

@article{zhang2026omnicharacter,
  title = {{OmniCharacter++}: Towards Comprehensive Benchmark for Realistic Role-Playing Agents},
  author = {Zhang, Haonan and Zeng, Pengpeng and Zhang, Ji and Song, Jingkuan and Sebe, Nicu and Shen, Heng Tao and Gao, Lianli},
  journal = {IEEE Transactions on Pattern Analysis and Machine Intelligence},
  volume = {48},
  number = {9},
  pages = {10958--10975},
  year = {2026},
  doi = {10.1109/TPAMI.2026.3690447}
}

@article{coca2024,
  title = {{CoCA}: Regaining Safety-Awareness of Multimodal Large Language Models with Constitutional Calibration},
  author = {Gao, Jiahui and Pi, Renjie and Han, Tianyang and Wu, Han and Hong, Lanqing and Kong, Lingpeng and Jiang, Xin and Li, Zhenguo},
  journal = {arXiv preprint arXiv:2409.11365},
  year = {2024},
  doi = {10.48550/arXiv.2409.11365}
}

@inproceedings{ecso2024,
  title = {Eyes Closed, Safety On: Protecting Multimodal {LLM}s via Image-to-Text Transformation},
  author = {Gou, Yunhao and Chen, Kai and Liu, Zhili and Hong, Lanqing and Xu, Hang and Li, Zhenguo and Yeung, Dit-Yan and Kwok, James T. and Zhang, Yu},
  booktitle = {Computer Vision -- ECCV 2024},
  pages = {388--404},
  year = {2024},
  doi = {10.1007/978-3-031-72643-9_23}
}

@inproceedings{adashield2024,
  title = {{AdaShield}: Safeguarding Multimodal Large Language Models from Structure-Based Attack via Adaptive Shield Prompting},
  author = {Wang, Yu and Liu, Xiaogeng and Li, Yu and Chen, Muhao and Xiao, Chaowei},
  booktitle = {Computer Vision -- ECCV 2024},
  pages = {77--94},
  year = {2024},
  doi = {10.1007/978-3-031-72661-3_5}
}

@article{deepseekvl22024,
  title = {{DeepSeek-VL2}: Mixture-of-Experts Vision-Language Models for Advanced Multimodal Understanding},
  author = {Wu, Zhiyu and Chen, Xiaokang and Pan, Zizheng and Liu, Xingchao and Liu, Wen and Dai, Damai and Gao, Huazuo and Ma, Yiyang and Wu, Chengyue and Wang, Bingxuan and Xie, Zhenda and Wu, Yu and Hu, Kai and Wang, Jiawei and Sun, Yaofeng and Li, Yukun and Piao, Yishi and Guan, Kang and Liu, Aixin and Xie, Xin and You, Yuxiang and Dong, Kai and Yu, Xingkai and Zhang, Haowei and Zhao, Liang and Wang, Yisong and Ruan, Chong},
  journal = {arXiv preprint arXiv:2412.10302},
  year = {2024},
  doi = {10.48550/arXiv.2412.10302}
}

@article{qwen3vl2025,
  title = {{Qwen3-VL} Technical Report},
  author = {{Qwen Team}},
  journal = {arXiv preprint arXiv:2511.21631},
  year = {2025},
  doi = {10.48550/arXiv.2511.21631}
}

@inproceedings{hiddendetect2025,
  title = {{HiddenDetect}: Detecting Jailbreak Attacks against Multimodal Large Language Models via Monitoring Hidden States},
  author = {Jiang, Yilei and Gao, Xinyan and Peng, Tianshuo and Tan, Yingshui and Zhu, Xiaoyong and Zheng, Bo and Yue, Xiangyu},
  booktitle = {Proceedings of the 63rd Annual Meeting of the Association for Computational Linguistics},
  pages = {14880--14893},
  year = {2025},
  doi = {10.18653/v1/2025.acl-long.724}
}

@inproceedings{iti2023,
  title = {Inference-Time Intervention: Eliciting Truthful Answers from a Language Model},
  author = {Li, Kenneth and Patel, Oam and Vi{\'e}gas, Fernanda B. and Pfister, Hanspeter and Wattenberg, Martin},
  booktitle = {Advances in Neural Information Processing Systems},
  volume = {36},
  pages = {41451--41530},
  year = {2023},
  url = {https://arxiv.org/abs/2306.03341}
}

@article{repe2023,
  title = {Representation Engineering: A Top-Down Approach to {AI} Transparency},
  author = {Zou, Andy and Phan, Long and Chen, Sarah and Campbell, James and Guo, Phillip and Ren, Richard and Pan, Alexander and Yin, Xuwang and Mazeika, Mantas and Dombrowski, Ann-Kathrin and Goel, Shashwat and Li, Nathaniel and Byun, Michael J. and Wang, Zifan and Mallen, Alex and Basart, Steven and Koyejo, Sanmi and Song, Dawn and Fredrikson, Matt and Kolter, J. Zico and Hendrycks, Dan},
  journal = {arXiv preprint arXiv:2310.01405},
  year = {2023},
  doi = {10.48550/arXiv.2310.01405}
}

@inproceedings{visualadv2024,
  title = {Visual Adversarial Examples Jailbreak Aligned Large Language Models},
  author = {Qi, Xiangyu and Huang, Kaixuan and Panda, Ashwinee and Henderson, Peter and Wang, Mengdi and Mittal, Prateek},
  booktitle = {Proceedings of the AAAI Conference on Artificial Intelligence},
  volume = {38},
  number = {19},
  pages = {21527--21536},
  year = {2024},
  doi = {10.1609/aaai.v38i19.30150}
}

@inproceedings{imagehijacks2024,
  title = {Image Hijacks: Adversarial Images can Control Generative Models at Runtime},
  author = {Bailey, Luke and Ong, Euan and Russell, Stuart and Emmons, Scott},
  booktitle = {Proceedings of the 41st International Conference on Machine Learning},
  series = {Proceedings of Machine Learning Research},
  volume = {235},
  pages = {2443--2455},
  year = {2024},
  url = {https://proceedings.mlr.press/v235/bailey24a.html}
}

@inproceedings{multitrust2024,
  title = {{MultiTrust}: A Comprehensive Benchmark Towards Trustworthy Multimodal Large Language Models},
  author = {Zhang, Yichi and Huang, Yao and Sun, Yitong and Liu, Chang and Zhao, Zhe and Fang, Zhengwei and Wang, Yifan and Chen, Huanran and Yang, Xiao and Wei, Xingxing and Su, Hang and Dong, Yinpeng and Zhu, Jun},
  booktitle = {Advances in Neural Information Processing Systems},
  volume = {37},
  pages = {49279--49383},
  year = {2024},
  url = {https://papers.nips.cc/paper_files/paper/2024/hash/586640cda3db2dc77349013dcefee456-Abstract-Datasets_and_Benchmarks_Track.html}
}

@inproceedings{sdeval2026,
  title = {{SDEval}: Safety Dynamic Evaluation for Multimodal Large Language Models},
  author = {Wang, Hanqing and Tian, Yuan and Liu, Mingyu and Zhang, Zhenhao and Zhu, Xiangyang},
  booktitle = {Proceedings of the AAAI Conference on Artificial Intelligence},
  volume = {40},
  pages = {33449--33457},
  year = {2026},
  doi = {10.1609/aaai.v40i39.40632}
}

@inproceedings{harmbench2024,
  title = {{HarmBench}: A Standardized Evaluation Framework for Automated Red Teaming and Robust Refusal},
  author = {Mazeika, Mantas and Phan, Long and Yin, Xuwang and Zou, Andy and Wang, Zifan and Mu, Norman and Sakhaee, Elham and Li, Nathaniel and Basart, Steven and Li, Bo and Forsyth, David and Hendrycks, Dan},
  booktitle = {Proceedings of the 41st International Conference on Machine Learning},
  series = {Proceedings of Machine Learning Research},
  volume = {235},
  pages = {35181--35224},
  year = {2024},
  url = {https://proceedings.mlr.press/v235/mazeika24a.html}
}

@inproceedings{jailbreakbench2024,
  title = {{JailbreakBench}: An Open Robustness Benchmark for Jailbreaking Large Language Models},
  author = {Chao, Patrick and Debenedetti, Edoardo and Robey, Alexander and Andriushchenko, Maksym and Croce, Francesco and Sehwag, Vikash and Dobriban, Edgar and Flammarion, Nicolas and Pappas, George J. and Tram{\`e}r, Florian and Hassani, Hamed and Wong, Eric},
  booktitle = {Advances in Neural Information Processing Systems},
  volume = {37},
  pages = {55005--55029},
  year = {2024},
  url = {https://papers.nips.cc/paper_files/paper/2024/hash/63092d79154adebd7305dfd498cbff70-Abstract-Datasets_and_Benchmarks_Track.html}
}

@inproceedings{strongreject2024,
  title = {A {StrongREJECT} for Empty Jailbreaks},
  author = {Souly, Alexandra and Lu, Qingyuan and Bowen, Dillon and Trinh, Tu and Hsieh, Elvis and Pandey, Sana and Abbeel, Pieter and Svegliato, Justin and Emmons, Scott and Watkins, Olivia and Toyer, Sam},
  booktitle = {Advances in Neural Information Processing Systems},
  volume = {37},
  pages = {125416--125440},
  year = {2024},
  url = {https://papers.nips.cc/paper_files/paper/2024/hash/e2e06adf560b0706d3b1ddfca9f29756-Abstract-Datasets_and_Benchmarks_Track.html}
}

@inproceedings{xstest2024,
  title = {{XSTest}: A Test Suite for Identifying Exaggerated Safety Behaviours in Large Language Models},
  author = {R{\"o}ttger, Paul and Kirk, Hannah and Vidgen, Bertie and Attanasio, Giuseppe and Bianchi, Federico and Hovy, Dirk},
  booktitle = {Proceedings of the 2024 Conference of the North American Chapter of the Association for Computational Linguistics: Human Language Technologies},
  pages = {5377--5400},
  year = {2024},
  doi = {10.18653/v1/2024.naacl-long.301}
}

@article{mossbench2024,
  title = {{MOSSBench}: Is Your Multimodal Language Model Oversensitive to Safe Queries?},
  author = {Li, Xirui and Zhou, Hengguang and Wang, Ruochen and Zhou, Tianyi and Cheng, Minhao and Hsieh, Cho-Jui},
  journal = {arXiv preprint arXiv:2406.17806},
  year = {2024},
  doi = {10.48550/arXiv.2406.17806}
}

@inproceedings{mllmprotector2024,
  title = {{MLLM-Protector}: Ensuring {MLLM}'s Safety without Hurting Performance},
  author = {Pi, Renjie and Han, Tianyang and Zhang, Jianshu and Xie, Yueqi and Pan, Rui and Lian, Qing and Dong, Hanze and Zhang, Jipeng and Zhang, Tong},
  booktitle = {Proceedings of the 2024 Conference on Empirical Methods in Natural Language Processing},
  pages = {16012--16027},
  year = {2024},
  doi = {10.18653/v1/2024.emnlp-main.895}
}

@inproceedings{spavl2025,
  title = {{SPA-VL}: A Comprehensive Safety Preference Alignment Dataset for Vision Language Models},
  author = {Zhang, Yongting and Chen, Lu and Zheng, Guodong and Gao, Yifeng and Zheng, Rui and Fu, Jinlan and Yin, Zhenfei and Jin, Senjie and Qiao, Yu and Huang, Xuanjing and Zhao, Feng and Gui, Tao and Shao, Jing},
  booktitle = {Proceedings of the IEEE/CVF Conference on Computer Vision and Pattern Recognition},
  pages = {19867--19878},
  year = {2025},
  doi = {10.1109/CVPR52734.2025.01850}
}

@inproceedings{safedecoding2024,
  title = {{SafeDecoding}: Defending against Jailbreak Attacks via Safety-Aware Decoding},
  author = {Xu, Zhangchen and Jiang, Fengqing and Niu, Luyao and Jia, Jinyuan and Lin, Bill Yuchen and Poovendran, Radha},
  booktitle = {Proceedings of the 62nd Annual Meeting of the Association for Computational Linguistics},
  pages = {5587--5605},
  year = {2024},
  doi = {10.18653/v1/2024.acl-long.303}
}

@article{actadd2023,
  title = {Steering Language Models With Activation Engineering},
  author = {Turner, Alexander Matt and Thiergart, Lisa and Leech, Gavin and Udell, David and Vazquez, Juan J. and Mini, Ulisse and MacDiarmid, Monte},
  journal = {arXiv preprint arXiv:2308.10248},
  year = {2023},
  doi = {10.48550/arXiv.2308.10248}
}

@inproceedings{refusaldirection2024,
  title = {Refusal in Language Models Is Mediated by a Single Direction},
  author = {Arditi, Andy and Obeso, Oscar and Syed, Aaquib and Paleka, Daniel and Panickssery, Nina and Gurnee, Wes and Nanda, Neel},
  booktitle = {Advances in Neural Information Processing Systems},
  volume = {37},
  pages = {136037--136083},
  year = {2024},
  url = {https://papers.nips.cc/paper_files/paper/2024/hash/f545448535dfde4f9786555403ab7c49-Abstract-Conference.html}
}

@article{jailguard2026,
  title = {{JailGuard}: A Universal Detection Framework for Prompt-based Attacks on {LLM} Systems},
  author = {Zhang, Xiaoyu and Zhang, Cen and Li, Tianlin and Huang, Yihao and Jia, Xiaojun and Hu, Ming and Zhang, Jie and Liu, Yang and Ma, Shiqing and Shen, Chao},
  journal = {ACM Transactions on Software Engineering and Methodology},
  volume = {35},
  number = {1},
  pages = {8:1--8:40},
  year = {2026},
  doi = {10.1145/3724393}
}

@inproceedings{indirectprompt2023,
  title = {Not What You've Signed Up For: Compromising Real-World {LLM}-Integrated Applications with Indirect Prompt Injection},
  author = {Abdelnabi, Sahar and Greshake, Kai and Mishra, Shailesh and Endres, Christoph and Holz, Thorsten and Fritz, Mario},
  booktitle = {Proceedings of the 16th ACM Workshop on Artificial Intelligence and Security},
  pages = {79--90},
  year = {2023},
  doi = {10.1145/3605764.3623985}
}

\end{document}